\documentclass{jfm}
\usepackage{subcaption}
\usepackage{graphicx}
\usepackage{newtxtext}
\usepackage{newtxmath}
\usepackage{natbib}
\usepackage[dvipsnames]{xcolor}
\usepackage{hyperref}
\usepackage{amsmath}
\usepackage{mathtools}
\usepackage{newtxtext}
\usepackage{multirow}

\hypersetup{
    colorlinks = true,
    urlcolor   = blue,
    citecolor  = black,
}

\newcommand{\RomanNumeralCaps}[1]
\linenumbers

\usepackage{tikz,tikz-3dplot} 
\definecolor{myred}{rgb}{0.6350, 0.0780, 0.1840}
\definecolor{myblue}{rgb}{0, 0.4470, 0.7410}
\definecolor{mygreen}{rgb}{0.4660, 0.6740, 0.188}
\usetikzlibrary{shapes, positioning, arrows.meta}

\usepackage{silence}

\title{A linear-theory-based correction for the actuator line method under unsteady conditions}

\author{El\'ias Alva\aff{1}
  \corresp{\email{eliasrean@ita.br}},
  Vitor G. Kleine\aff{1},
 \and Andr\'e V.G. Cavalieri\aff{1}}

\affiliation{\aff{1}Divis\~{a}o de Engenharia Aeron\'autica e Aeroespacial, Instituto Tecnol\'ogico de Aeron\'autica,  S\~{a}o Jos\'{e} dos Campos, SP, 12228-900, Brazil}

\begin{document}

\maketitle

\begin{abstract}

Although the actuator line method (ALM) is computationally efficient for high-fidelity rotating blade simulations, it often exhibits inaccuracies in unsteady regimes due to its open parameter $\varepsilon$ (smearing parameter of the Gaussian function used as the spatial support, or kernel, of lift and drag forces of an airfoil with chord $c$). To address this limitation, a correction method based on linear theory is developed for the ALM. To achieve this, we model the quasi-steady lift associated with the ALM response by isolating and removing the kernel-induced velocity from the sampled velocity. Subsequently, we employ the Wagner function (aerodynamic response to step changes in angle of attack) to compute the corrected unsteady lift response. The method is validated employing two-dimensional ALM simulations for pitching and plunging motions across various values of $\varepsilon/c$ and reduced frequencies $k$, showing excellent agreement with Theodorsen's theory. Crucially, the robustness of this quasi-steady velocity modeling framework establishes the basis for applications beyond 2D linear theory; by accurately modeling the quasi-steady velocity response free from the influence of the Gaussian smearing parameter, it enables target $\varepsilon/c$ substitution and opens a clear path to extend the correction to three-dimensional simulation environments where classical analytical functions are non-applicable. Thus, combined with a straightforward 2D implementation and negligible error, this approach serves as a valuable tool for unsteady aerodynamics and aeroelasticity under complex operating conditions.
\end{abstract}

\section{Introduction}

The actuator line method (ALM) has become a cornerstone framework for numerical simulations of wind turbines and is increasingly adopted across a large range of applications in rotating machinery and aerodynamic configurations, including propellers, propeller-airframe interactions, and fixed-wing aircraft \citep{sorensen2002numerical,wickersheim2024noise,kleine2023simulating}. By replacing physical surface boundary layer resolution with body forces distributed via a regularizing kernel, typically parameterized by a smearing width $\varepsilon$, the ALM drastically reduces computational cost. This efficiency has enabled its development in complex flow regimes, such as wind turbines operating in sheared atmospheric boundary layers \citep{troldborg2014simple,sorensen2015simulation,xu2024numerical}, oscillating wind turbines \citep{arabgolarcheh2022modeling,kleine2022stability,wang2024wake}, aeroelastic analyses \citep{andersen2016statistics,trigaux2024investigation,chuang2025investigation}, and aeroacoustic predictions \citep{wickersheim2024noise}.

%In classical aerodynamics, such as Prandtl’s lifting-line theory, the induced velocity is determined by applying the Biot-Savart law to a vortex filament. In this theory, the induced velocity $V$ from a semi-infinite vortex filament is defined as $V = {\Gamma}/{(4\pi r)}$, where $\Gamma$ is the circulation and $r$ is the distance from the filament. 
%However, in the ALM, the finite resolution of Navier-Stokes simulations requires the body force to be spread using a Gaussian kernel, otherwise for low values of $r$ the solution, i.e in the actuator point, the solution blow up. 
However, a fundamental limitation of the three-dimensional ALM simulations stems from the finite resolution of Navier–Stokes simulations, which requires the body force to be regularized using a Gaussian kernel to prevent numerical instabilities at the actuator point.
This regularized body force introduces a velocity discrepancy close to the actuator point, resulting from the fundamental difference between an analytical infinitesimal vortex filament and the smeared Gaussian representation used in the ALM (see \cite{shives2013mesh}).

In recent years, the limitations imposed by the Gaussian kernel in three-dimensional steady flows have been addressed through various correction methods. The recovery of the missing velocity caused by the ALM has been investigated by several research groups \citep{meyer2019vortex,martinez2019filtered,daug2020new,kleine2023non}, leading to improved accuracy and opening new applications employing the ALM for more complex configurations \citep{kleine2023simulating}. Nevertheless, despite enhancing performance, existing ALM smearing corrections for three-dimensional effects depend exclusively on a steady-aerodynamics assumption.

Recently, research has begun to focus on the unsteady behavior of the two-dimensional ALM \citep{taschner2025unsteady,alva2026applicability}. These works introduced a linear theory within the ALM context to derive analytical functions describing the induced velocity by Gaussian kernels, which were further validated by simulations. Based on this formulation, \cite{alva2026applicability} conducted a systematic frequency analysis to evaluate the unsteady response of the ALM against Theodorsen's theory. This study revealed a specific range of $\varepsilon/c$ values (between 0.33 and 0.4, as also observed by \cite{taschner2025unsteady}) where the discrepancy in the unsteady circulatory lift is minimized, for reduced frequencies up to 0.5, although discrepancies persist for values outside this range and grow with reduced frequency. 

This limitation highlights the critical role of the smearing parameter $\varepsilon$ in uncorrected unsteady ALM frameworks. While standard ALM simulations typically target higher values ($\varepsilon/c > 1$) to reduce computational costs, the method filters the vorticity shed by high-frequency perturbations associated with larger wavenumbers \citep{kleine2022onstability}, specifically those with wavelengths smaller than the characteristic kernel width ($\lambda < \varepsilon$). This occurs because the magnitude of the wavelength associated with the oscillations is smaller than the smearing parameter, resulting in a smeared shed vorticity. Consequently, previous studies \citep{taschner2025unsteady,alva2026applicability} emphasize that acceptable accuracy under unsteady conditions requires values of $\varepsilon/c$ around 0.33-0.4, which consequently require finer mesh resolutions. More fundamentally, these findings highlight a fundamental limitation: relying on steady-state lift coefficients is inherently inadequate for accurately capturing aerodynamic phenomena in highly-unsteady regimes, for coarser meshes commonly used in ALM applications.

%This issue highlights the critical role of the smearing parameter $\varepsilon$ in uncorrected unsteady ALM frameworks. Standard ALM simulations typically target higher values ($\varepsilon/c > 2$) to reduce computational costs. However, from a frequency-domain perspective, high-frequency perturbations associated with larger wavenumbers, specifically those with wavelengths smaller than the characteristic kernel width ($\lambda < \varepsilon$), are not well resolved spatially, because the magnitude of the wavenumber associated with the smearing parameter is of the same order as the wavenumber of the perturbations. As noted in previous studies \citep{martinez2017optimal,taschner2025unsteady,alva2026applicability}, obtaining acceptable accuracy under unsteady conditions requires small $\varepsilon$ values, which in turn demands finer mesh resolutions. Furthermore, these findings highlight a fundamental limitation: relying on steady-state lift coefficients is inherently inadequate for accurately capturing aerodynamic phenomena in highly-unsteady regimes.

In this work, we develop an unsteady correction method for the ALM based on linear theory. To achieve this, we first utilize an indicial function derived from linear theory \citep{taschner2025unsteady} to isolate and determine the quasi-steady lift associated with the instantaneous ALM results. We then employ this quasi-steady lift response as an input to the Wagner function, the correct indicial function for unsteady aerodynamics, applying Duhamel's integral approach to compute the final, corrected unsteady lift. This correction enables the use of arbitrary $\varepsilon/c$ values in ALM simulations while maintaining high consistency with unsteady theory, thus uncoupling the mesh refinement from aerodynamic accuracy.

This paper is structured as follows. \S 2 describes the theoretical framework, the proposed unsteady ALM correction method, and the numerical setup. \S 3 first determines the quasi-steady lift response of the ALM using the indicial function from linear theory, validates the correction method for pitching and plunging motions against Theodorsen's theory, and proposes a lift correction based on a target smearing parameter. Finally, \S 4 presents the conclusions.

\section{Methods}
\label{Methods}

%\subsection{Circulatory versus non-circulatory terms}

Since the ALM lacks a physical airfoil surface, it cannot natively represent fluid-inertial pressure integration. Due to the absence of an explicit surface in ALM simulations, the non-circulatory terms (apparent mass terms) were not considered in \cite{alva2026applicability}. These terms were discussed in \cite{taschner2025unsteady}, whose results support the assessment that the ALM does not capture the non-circulatory terms. The linear model of the ALM \citep{taschner2025unsteady,alva2026applicability} indicates that including the non-circulatory terms in the lift coefficient applied to the fluid in the ALM simulations would lead to vorticity being shed to the wake by these terms. This is inconsistent with the underlying physics because the apparent mass effects should not shed vorticity.

Therefore, in the present work, we follow the approach proposed by \cite{Kleine2026study}, according to which non-circulatory terms should be excluded from the lift coefficient used to compute the aerodynamic forces applied to the flow solver. When required, for instance, to determine the total aerodynamic forces or to provide input to structural dynamics solvers, these contributions can be added separately after computing the ALM circulatory lift, without being applied to the fluid in the Navier-Stokes equations. This approach is currently being employed in fluid-structure interactions using ALM \citep{quesada2026numerical,Sa2026computationally}.

Thus, adopting this approach, the non-circulatory terms are calculated analytically and independently of the value of the smearing parameter. Given that the non-circulatory terms are, by construction, identical to the values found in the classical theory, the present work focuses only on the circulatory terms.

\subsection{Unsteady lift based on Wagner's function and Duhamel's integral}

Restricting the analysis to circulatory lift ensures a consistent baseline comparison against Theodorsen's classical theory \citep{theodorsen1935general}. This term can be calculated using Wagner's function ($\phi$) \citep{wagner1925entstehung} through Duhamel's integral. Following \cite{bisplinghoff2013aeroelasticity}, the lift associated with the circulatory term is described by:
\begin{equation}
    L = a_0 \rho U_{\infty} b \left[ w(0)\phi(s) +  \int^{s}_{0}\frac{d w(\sigma)}{d \sigma} \phi (s-\sigma) d(\sigma) \right],
\end{equation}
where $U_{\infty}$ is the free stream velocity, $\rho$ is the fluid density, $b = c/2$ is the semi-chord, $\sigma$ is the integration variable for time, $s = U_{\infty}t/b$ is dimensionless time based on semi-chord, the slope of the lift coefficient is $a_0= dC_l/d\alpha = 2\pi$, and the instantaneous vertical velocity $w$ or the quasi-steady approximation of the instantaneous angle of attack, normalized by the free-stream velocity is defined as:
\begin{equation}
    w^* = \dot h^* + \alpha_g + (1/2-a)\dot \alpha_g^*,
\end{equation}
where $h$ is the vertical displacement, $\alpha_g$ is the geometric angle of attack, and $a$ is the distance between the rotation axis and the mid-chord, and the superscript $^*$ indicates non-dimensional values. The unsteady lift in its non-dimensional form is given by
\begin{equation}
    C_{l} = a_0 \left[ w^*(0)\phi(s) + \int^{s}_{0}\frac{d w^*(\sigma)}{d \sigma} \phi (s-\sigma) d(\sigma) \right],
    \label{eq:cl_duhamel_disc}
\end{equation}
and applying integration by parts to the second term of (\ref{eq:cl_duhamel_disc}) yields
\begin{equation}
    C_{l} = {C_l}_{QS}(w(s))\phi(0) + \int^{s}_{0} {C_l}_{QS}(w(\sigma)) \dot \phi (s-\sigma) d(\sigma),
    \label{eq:cl_duhamel_disc_v2}
\end{equation}
where ${C_l}_{QS}(w) = a_0 w^*$ is the quasi-steady lift. The discretized form of the lift equation in the time domain is then expressed as:
\begin{equation}
    C_{l}(n\Delta t ) = {C_{l}}_{QS}(w^*(n\Delta t)) \phi(0) + \sum^{n-1}_{i=0}[\phi((n-i)\Delta t^*) - \phi((n-i-1)\Delta t^*)]{C_{l}}_{QS}(w^*(i\Delta t)),
    \label{eq:discretized_unsteady_lift}
\end{equation}
where $n \Delta t$ represents the time at the $n$-th step, and $i$ denotes the time step index from $0$ to $n-1$. In this equation, the first term accounts for the lift at the current time step, while the second term represents the accumulated influence of the lift history due to the change in the indicial function.

Although the Duhamel approach can be used to reconstruct the unsteady lift in ALM simulations in agreement with analytical solutions, the instantaneous quasi-steady angle of attack is not generally known in advance. In this work, since the baseline corresponds to an isolated two-dimensional airfoil undergoing a prescribed motion in a uniform free stream, the quasi-steady lift can indeed be calculated analytically. However, for more complex flow configurations (such as those involving sheared or turbulent inflows, or three-dimensional effects), only the velocity sampled at the control point is known, which is already affected by the velocity induced by the unsteady wake. This leaves the quasi-steady lift unknown and precludes the direct evaluation of (\ref{eq:discretized_unsteady_lift}). To address this limitation, we must first establish how this instantaneous quasi-steady velocity is extracted directly from the flow field in the ALM.

% Although the Duhamel approach can be used to reconstruct the unsteady lift in the ALM simulations to obtain results according to the analytical solutions, the instantaneous quasi-steady angle of attack is not a known variable. In this work, since the baseline is a well-known case (2D thin airfoil), the quasi-steady lift can be calculated analytically. However, for complex flow configurations (such as cases with incident turbulence, tridimensional effects, etc), only the sampled velocity in the control point is known, which is affected by the velocity induced by the unsteady wake%, thereby rendering the use of \ref{eq:discretized_unsteady_lift} impossible, since it requires the isolated quasi-stationary velocity
% . This makes the quasi-steady lift unknown and precludes the direct evaluation of (\ref{eq:discretized_unsteady_lift}) for complex flow configurations. To address this limitation, we must first establish how this instantaneous quasi-steady velocity is extracted from the flow field in the ALM.

%%%%%%%%%%%%%%%%%%%%%%%%%%%%%%%%%%%%%%%%%%%%%%%%%%%%%%%%%%%
%%%%%%%%%%%%%%%%%%%%%%%%%%%%%%%%%%%%%%%%%%%%%%%%%%%%%%%%%%%

\subsection{Modeling the quasi-steady velocity associated with the ALM}
\label{subsec:quasi-steady_velocity}

In the ALM, under a linear approximation, the sampled velocity $u_y^s$ obtained from the numerical simulation for the actuator line can be modeled as the sum of the quasi-steady velocity $u_y^{QS}$ and the induced velocity $u_y^{v*}$:
\begin{equation}
    {u_y^s}^* \approx {u_y^{QS}}^* + u_y^{v*}.
    \label{eq:sample_velocity}
\end{equation}
Regarding the velocity in the $x$-direction ($u_x^s$), neglecting drag effects yields a value corresponding to the free-stream velocity under this linear framework. In standard ALM simulations, only the total sampled velocity (${u_y^s}^*$) is directly accessible. To address this, a key contribution of this study is modeling the quasi-steady velocity component within the ALM framework. By estimating the induced velocity, explained in the next subsection and obtained through (\ref{eq:uy_gamma}), the velocity associated with quasi-steady motion can be isolated:\begin{equation}
    {u_y^{QS}}^* \approx {u_y^s}^* - u_y^{v*}.
    \label{eq:qs_velocity}
\end{equation}
Consequently, the relative quasi-steady velocity associated with the lift is defined as:
\begin{equation}
    u_{ry}^{QS*} = u_y^{QS*}-u^{a*}_y = {u_y^s}^* -u_y^{v*}- u^{a*}_y = u_{ry}^*-u^{v*}_y,
    \label{eq:u_relations}
\end{equation}
where $u^{a*}_y$ represents the airfoil velocity (for pure pitching motion $u^{a*}_y = -\dot h^* = 0$), and $u_{ry}^* = {u_y^s}^* - u^{a*}_y$ is the total relative velocity sampled at the control point. Through this formulation, the quasi-steady lift angle of attack and then the quasi-steady lift coefficient can be accurately evaluated from the numerical simulation as long as the induced velocity can be calculated.

%%%%%%%%%%%%%%%%%%%%%%%%%%%%%%%%%%%%%%%%%%%%%%%%%%%%%%%%%%%
%%%%%%%%%%%%%%%%%%%%%%%%%%%%%%%%%%%%%%%%%%%%%%%%%%%%%%%%%%%

\subsection{Indicial function and induced velocity for a two-dimensional unsteady lift in the ALM}
\label{subsec:indicial_induced}

Physically, under unsteady flow conditions, the Gaussian kernel produces a spatial velocity distortion analogous to the missing velocity observed in steady regimes \citep{meyer2019vortex,martinez2019filtered,daug2020new,kleine2023non} . However, in unsteady conditions, an additional phase lag and amplitude discrepancy emerge between the instantaneous kinematic motion and the sampled ALM velocity. %This non-stationary effect arises because the time-dependent shed wake vorticity, combined with the spatial spreading of the Gaussian kernel, fails to resolve wake structures with wavelengths on the order of the smearing parameter. As the airfoil oscillates, this spatial smearing causes the kernel-induced velocity to lag behind the instantaneous kinematic forcing. 
To account for this behavior, the indicial function associated with two-dimensional unsteady lift for a smeared vortex centered at $(0,0)$ is obtained in \cite{taschner2025unsteady} as:

\begin{equation}
    \varphi(t^*) = - \frac{1}{t^*} \left( 1 - \exp{\left( - t^{*2} \right)} \right),
\end{equation}
where the non-dimensional time is defined as $t^*=U_{\infty}t/\varepsilon$ (related to $s =\varepsilon t^*/b$) using $U_{\infty}$ and $\varepsilon$ as reference free stream velocity and the smearing length parameter, respectively. The non-dimensional induced velocity becomes:
\begin{equation}
    u_y^{v*} = \varphi(t^*) \Gamma^*,
    \label{eq:uy_gamma}
\end{equation}
where $\Gamma^* =F_l/\rho U_{\infty}$ is the circulation, and $F_l$ is the lift force. The induced velocity at the control point for a smeared vortex passing through the control point up to $n\Delta t$ can be calculated using Duhamel's integral approach, following \cite{taschner2025unsteady}. In this paper, we employ a discretized version of this approach, which stems from applying integration by parts to the integral term. The discrete form of the equation is thus expressed as:
\begin{equation}
    u_y^{v*}(n\Delta t) = \sum_{i=0}^{n-1} \left[ \varphi((n-i)\Delta t^*) -\varphi((n-i-1)\Delta t^*) \right] \Gamma^* (i\Delta t).
\end{equation}
Finally, applying the relation $\Gamma^* = c^* C_l/2$, where $c^*=c/\varepsilon$ is the non-dimensional chord length and $C_l$ is the lift coefficient, the induced velocity becomes:
\begin{equation}
    u_y^{v*}(n\Delta t) = \frac{c^*}{2}\sum_{i=0}^{n-1} \left[ \varphi((n-i)\Delta t^*) -\varphi((n-i-1)\Delta t^*) \right] C_l (i\Delta t).
    \label{eq:discretized_induced_velocity}
\end{equation}

\noindent Knowing the instantaneous induced velocity, it is possible to evaluate the quasi-steady lift associated with the ALM. %Equation (\ref{eq:discretized_unsteady_lift}) is then applied by replacing the analytical lift coefficient term ${C_l}_{QS}$ with the ALM quasi-steady lift.

%%%%%%%%%%%%%%%%%%%%%%%%%%%%%%%%%%%%%%%%%%%%%%%%%%%%%%%%%%
%%%%%%%%%%%%%%%%%%%%%%%%%%%%%%%%%%%%%%%%%%%%%%%%%%%%%%%%%%

\subsection{Two-dimensional ALM correction model}
\label{subsec:2Dcorrection}

In the ALM framework, the unsteady lift can be described as follows:
\begin{equation}
    {C_{l}}^{ALM}(\alpha_m) = a_0 \left[\alpha_g + \arctan \left(\frac{u_{ry}}{u_{rx}}\right) + (1/2 -a)\dot \alpha_g^* \right]= a_0 \alpha_m,
    \label{eq:alpha_alm_qs}
\end{equation}
where $a_0$ is the lift curve slope, and $\alpha_m= \alpha_g + \arctan \left(u_{ry}/u_{rx}\right) + (1/2 -a)\dot \alpha_g^*$ is the modified angle of attack in the ALM. It is important to highlight the significance of the pitch rate $\dot \alpha_g$ in (\ref{eq:alpha_alm_qs}) to ensure consistency with unsteady aerodynamics, as previously concluded in \cite{alva2026applicability}. By linearizing the second term and applying (\ref{eq:qs_velocity}) and (\ref{eq:u_relations}), we obtain:
\begin{equation}
    \arctan{\left( \frac{u_{ry}}{u_{rx}} \right)} = \arctan{\left( \frac{u_y^{s} - u_y^{a}}{u_{rx}}\right)} \approx \frac{u_y^{s}}{U_{\infty}}+\frac{-u_y^{a}}{U_{\infty}}=u_y^{s*}-u_y^{a*} = {u_{ry}^{QS}}^* + u_y^{v*}.
    \label{eq:lin_us}
\end{equation}
Analogously, the quasi-steady lift in the ALM can be expressed as:
\begin{equation}
    \begin{split}
        {C_l}_{QS}^{ALM}(\alpha_{mQS}) = & a_0 \left[\alpha_g + \arctan \left(\frac{u_{ry}^{QS}}{u_{rx}^{QS}}\right) + (1/2-a)\dot \alpha_g^* \right], \\
        \approx & a_0 \left[\alpha_g + {u_{ry}^{QS}}^* + (1/2-a)\dot \alpha_g^* \right] =a_0 \alpha_{mQS},
    \end{split}
    \label{eq:alpha_qs}
\end{equation}
where, due to the thin airfoil assumption in our study case, the drag is neglected and it is considered that ${u_{rx}^{QS}} =  {u_{x}^{s}} \approx U_{\infty}$ .
By combining (\ref{eq:alpha_alm_qs}),  (\ref{eq:lin_us}), and (\ref{eq:alpha_qs}), we obtain the following equation:
\begin{equation}
    {C_{l}}^{ALM}(\alpha_m) = a_0 \left[\alpha_g + u_{ry}^{QS*}  + (1/2-a)\dot \alpha_g^* + u_y^{v*} \right],
    \label{eq:cl_alm_qs}
\end{equation}
\begin{equation}
    {C_l}^{ALM}(\alpha_m) = {C_l}_{QS}^{ALM}(\alpha_{mQS})+ a_0\left({u_y^{v*}}\right),
    \label{eq:cl_alm_qs_us}
\end{equation}
where $u_y^{v*}$ is the induced velocity at the control point described by (\ref{eq:uy_gamma}). Consequently, the value of the quasi-steady lift is given as:
\begin{equation}
     {C_l}_{QS}^{ALM}(\alpha_{mQS}) = {C_l}^{ALM}(\alpha_m) - a_0\left({u_y^{v*}}\right).
     \label{eq:cl_qs_alm}
\end{equation}
Thus, substituting (\ref{eq:discretized_induced_velocity}) into (\ref{eq:cl_qs_alm}), the quasi-steady lift in the ALM simulations for a discretized time step can be calculated as:
\begin{equation}
    \begin{split}
        {{C_l}}_{QS}^{ALM}(n\Delta t) = &{{C_l}}_{QS}^{ALM}(\alpha_{mQS}(n\Delta t)) \\= &{C_l}^{ALM}(\alpha_{m}(n\Delta t)) 
         \\ &- \frac{a_0 c^*}{2} \sum_{i=0}^{n-1} \left[ \varphi((n-i)\Delta t^*) - \varphi((n-i-1)\Delta t^*) \right] {C_l}_{cor}^{ALM}(i\Delta t),
    \end{split}
    \label{eq:cl_qs_alm_disc}
\end{equation}
where ${C_l}_{cor}^{ALM}(i\Delta t)$ denotes the historical record of the corrected unsteady load. To properly account for wake memory effects, this history vector stores values from all preceding time steps, enabling the evaluation of the induced velocity feedback at the current instance $n\Delta t$. Substituting the quasi-steady lift from (\ref{eq:cl_qs_alm_disc}) into the discretized unsteady lift formulation yields the final expression for the ALM corrected unsteady lift:
\begin{equation}
    \begin{split}
    {C_l}_{cor}^{ALM}(n\Delta t ) = &{C_{l}}_{QS}^{ALM}(\alpha_{mQS}(n\Delta t)) \phi(0) \\ &+ \sum^{n-1}_{i=0}[\phi((n-i)\Delta t^*) - \phi((n-i-1)\Delta t^*)]{C_{l}}_{QS}^{ALM}(\alpha_{mQS}(i\Delta t)),
    \end{split}
\label{eq:correted_unsteady_lift_ALM}
\end{equation}
yielding results that closely align with Theodorsen's theory for oscillatory motion.

\subsection{Numerical methods and study case}
\label{sec:numerical_methods}

The ALM is implemented in Dedalus solver \citep{burns2020dedalus}. Dedalus is an open-source framework that permits the solution of differential equations by spectral methods. To evaluate the unsteady response of the ALM and the correction presented in the previous section, we simulate a symmetrical thin airfoil (i.e., a lift curve slope $a_0 = 2\pi$) undergoing a pitching and plunging motion and compare the results of the proposed correction against the theoretical predictions of Theodorsen's function. The Navier-Stokes (N-S) equations adopted for the ALM approach follow the methodology in \cite{alva2026applicability}.

\begin{figure}
    \centering
    \includegraphics[width=1.0\linewidth]{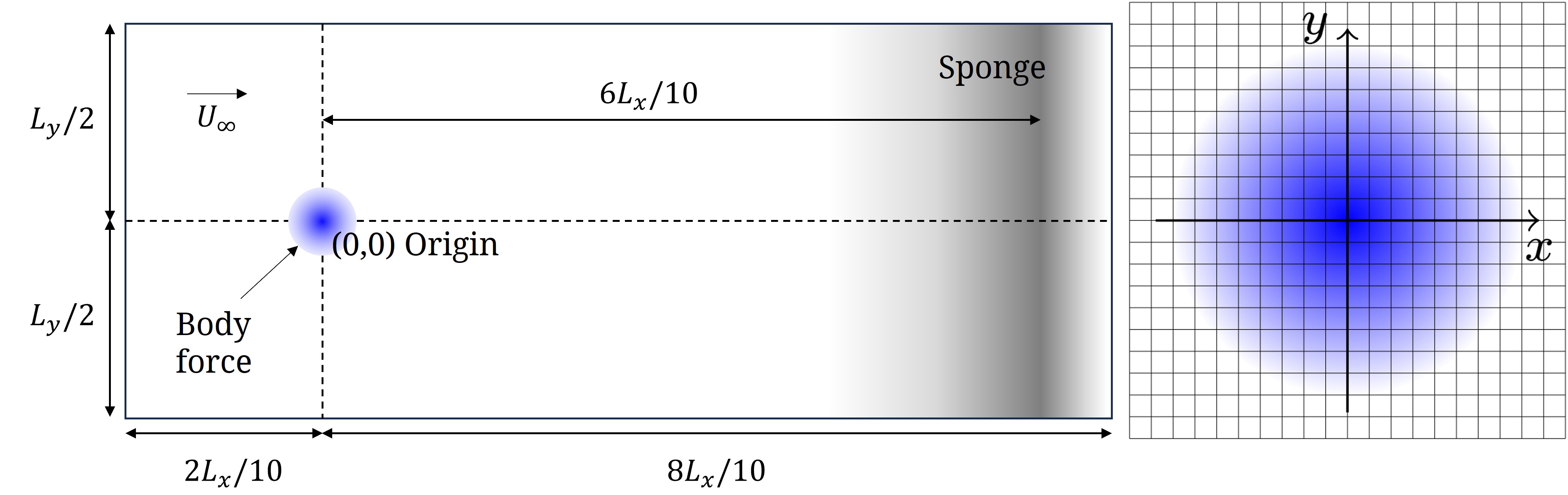}
    \caption{Frame on the left illustrates the schematic of the computational domain for the fluid flow simulation. The coordinate origin $(0,0)$ is centered at the body force location. The domain dimensions are defined relative to $L_x$ and $L_y$, featuring a free-stream velocity $U_\infty$. A sponge layer (which intensity is represented as a gray colormap close to the outlet), located close to $6L_x/10$, is implemented at the outlet to absorb the wake. Frame on the right displays a localized view of the mesh, with a constant discretization and the spatial influence of the Gaussian Kernel (in blue scale).}
    \label{fig:mesh}
\end{figure}

The smearing parameter is fixed at $\varepsilon= 1$, which means that the chord length varies for each ratio of $\varepsilon/c = \varepsilon^*$. The Reynolds number is fixed at $Re = \varepsilon \rho_{\infty} U_{\infty}/{\mu} = 10^6$, where $\rho_{\infty} =1$ is the fluid density, $U_{\infty} = 1$ is the free-stream velocity, and $\mu$ is the dynamic viscosity. The pitching and plunging motion are defined as: 
    \begin{equation}
        \alpha_g = \alpha_0 \cos{\Omega t},
       \label{eq:alpha}
    \end{equation}
    \begin{equation}
        h = h_0 \cos{\Omega t},
       \label{eq:h}
    \end{equation}
where $\alpha_0 = 1^{\circ}$, $h_0 = 0.01\varepsilon$, and $\Omega$ is the angular frequency related to the reduced frequency as $k = \Omega  c/2U_{\infty}$. Simulations are conducted for three values of $\varepsilon^* = 0.25, 0.4$ and 2.0. 
The domain dimensions are selected to facilitate the capture of the wake effects for all values of $k$ through at least four wavelengths related to the values of $k$ by $\lambda = 2 b\pi/k$ the harmonic oscillation. 
\begin{table}
  \begin{center}
    \def~{\hphantom{0}}
    \setlength{\tabcolsep}{10pt}
    \begin{tabular}{lccc}
      
      $\varepsilon^*$ & Reduced frequency, $k$ & Domain in x-axis, $L_x$ & Domain in y-axis, $L_y$ \\[3pt]
      $0.25$           & $0.1\text{--}0.2$ & 800 & 128 \\
      $0.4, 2$       & $0.1\text{--}0.2$ & 256 & ~64 \\
      $0.25, 0.4, 2$ & $0.3\text{--}0.4$ & 256 & ~48 \\
      $0.25, 0.4, 2$ & $0.4\text{--}0.6$ & 128 & ~48 \\
      $0.25, 0.4, 2$ & $0.7\text{--}1$ & 128 & ~32 \\
      $0.25, 0.4, 2$ & $\text{--}^*$ & 1000 & ~128 \\
      
    \end{tabular}
    \caption{Simulation parameters for various smearing parameter over chord ratios $\varepsilon/c$ and reduced frequencies $k$. Domain dimensions ($L_x$ and $L_y$) are non-dimensionalized by $\varepsilon$. ($^*$) The last row shows the domain values for the indicial problem simulations, where a reduced frequency is not applicable.}
    \label{tab:params}
  \end{center}
\end{table}
Table \ref{tab:params} shows the values of the domain dimensions for different cases of $\varepsilon^*$ and $k$, where $L_x$ represents the domain in the streamwise direction and $L_y$ is in the vertical direction. The inlet ($-2L_x/10$) and outlet ($8L_x/10$) locations are in function of the streamwise domain, and equidistant for the vertical domain. For the indicial problem case (last row of Table \ref{tab:params}), a larger domain is employed to properly capture the long-term wake development and prevent spurious boundary reflections of low-frequency disturbances. Furthermore, the airfoil is located at the center of the mesh domain, as Figure \ref{fig:mesh} illustrates. The discretization of the mesh used is $\Delta_{xy} = \varepsilon/4$ \citep{shives2013mesh} to adequately resolve the vortices and reduce the error in the angle of attack. In the streamwise direction a periodic Fourier basis is chosen, with the use of a fringe zone detailed next to avoid disturbances to reenter the domain as they are advected at the downstream boundary. For the vertical domain a sine/cosine basis is employed, such that free-slip conditions are imposed in the top and bottom boundaries.

% \begin{figure}
%     \centering
%     \begin{subfigure}[b]{0.7\textwidth}
%         \centering
%         \includegraphics[width=1.0\linewidth]{figures/sketch2.jpg}
%         \caption{}
%         \label{fig:ALM_corr1}
%     \end{subfigure}
%     \hfill
%     \begin{subfigure}[b]{0.25\textwidth}
%         \centering
%         \includegraphics[width=1.00\linewidth]{figures/epsilondetails.jpg}
%         \caption{}
%         \label{fig:ALM_corr2}
%     \end{subfigure}
%     \caption{Schematic of the computational domain for the fluid flow simulation. The coordinate origin $(0,0)$ is centered at the body force location. The domain dimensions are defined relative to $L_x$ and $L_y$, featuring a free-stream velocity $U_\infty$. A sponge layer of width $12L_x/125$ is implemented at the outlet to absorb the wake.}
%     \label{fig:mesh}
% \end{figure}

A fringe zone is placed close to $6L_x/10$ to absorb the wake. The fringe zone is added as a forcing term $\sigma (\mathbf{u -u_0})$ into the Navier-Stokes equation, with a damping parameter $\sigma$ and a velocity reference $u_0$ to force the velocity terms to the free stream values. To mitigate the numerical instabilities caused by the large wavenumbers, we add a hyperviscosity filter term to the equations as a body force term $\nu_h \textit{D}^6(\textbf{u})$. The hyperviscosity coefficient $\nu_h$ is carefully selected to ensure the dissipation of small-scale velocity fluctuations without affecting the resolved flow scales.
\section{Method validation}

\subsection{Quasi-steady lift associated to the ALM}

\begin{figure}
    \centering
    \includegraphics[width=0.9\linewidth]{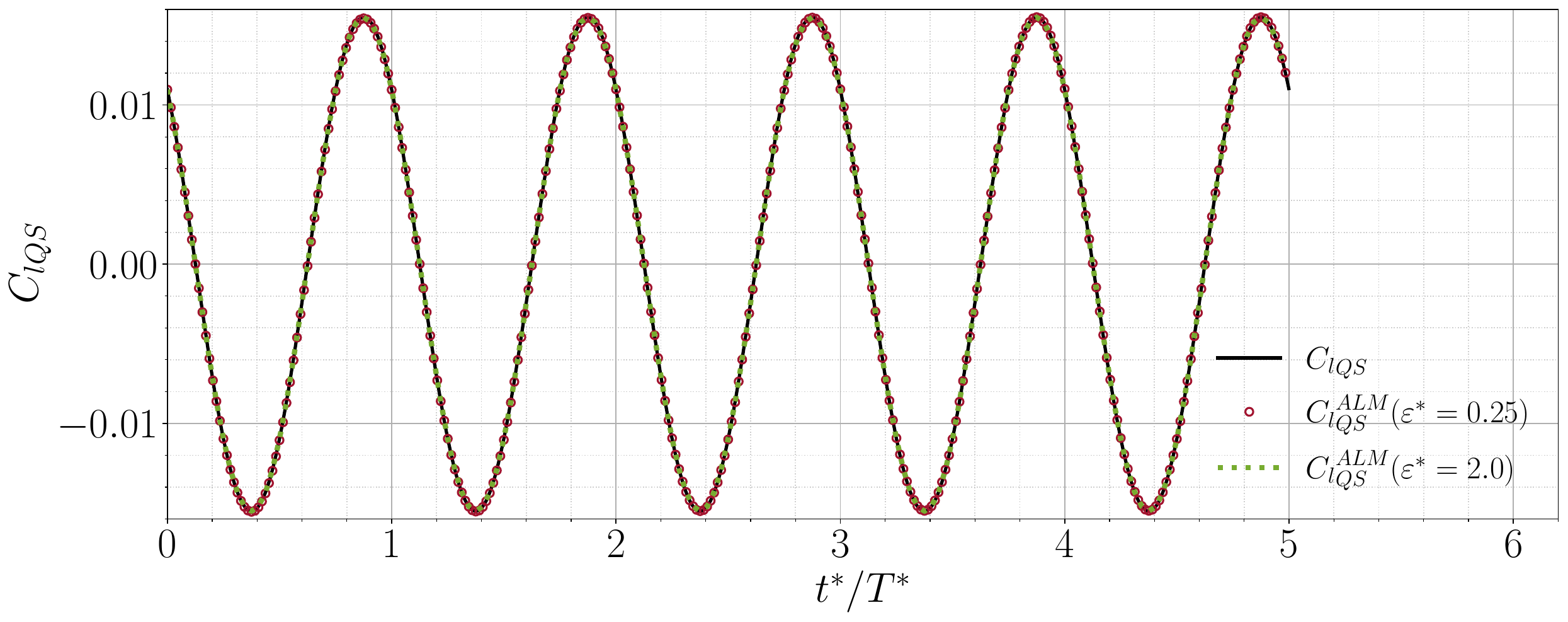}
    \caption{Comparison of the quasi-steady lift coefficient response. The reference harmonic motion response is plotted as a black solid line (see (\ref{eq:cl_qs_alphag})), while the present model (see (\ref{eq:cl_qs_alm_disc})) is plotted in markers (for $\varepsilon^* = 0.25$ and $2$, respectively), representing the quasi-steady lift associated with the harmonic pitching (i.e., the geometrical change of the angle of attack) for a reduced frequency $k = 1$.}
    \label{fig:Cl_QS_val}
\end{figure}

The quasi-steady velocity model described in \S \ref{subsec:quasi-steady_velocity} is validated in this section in terms of the lift coefficient. To this end, (\ref{eq:cl_qs_alm_disc}) is employed, where the induced velocity caused by the Gaussian kernel is subtracted from the sampled ALM velocity. Figure \ref{fig:Cl_QS_val} shows the theoretical quasi-steady lift coefficient associated with harmonic pitching in a black line, defined as:
\begin{equation}
    {C_l}_{QS}({\alpha_g}) = a_0\left[ \alpha_g + (1/2-a)\dot\alpha_g\right], 
    \label{eq:cl_qs_alphag}
\end{equation}
against the modeled ALM quasi-steady lift coefficient for $ \varepsilon^* = 0.25$ and $\varepsilon^* = 2$ in red and green markers, respectively. The figure reveals excellent agreement between the reference quasi-steady lift and the proposed model. 

%Physically, under unsteady flow conditions, the Gaussian kernel produces a spatial velocity distortion analogous to the velocity deficit observed in steady regimes. However, in unsteady conditions, an additional phase lag and amplitude discrepancy emerge between the instantaneous kinematic motion and the sampled ALM velocity. This non-stationary effect arises because the time-dependent shed wake vorticity, combined with the spatial spreading of the Gaussian kernel, fails to resolve wake structures with wavelengths on the order of the smearing parameter ($\lambda \approx \varepsilon$). As the airfoil oscillates, this spatial smearing causes the kernel-induced velocity to lag behind the instantaneous kinematic forcing. 
The present linear formulation successfully isolates and removes this artificial kernel-induced velocity for any chosen regularization parameter, thereby recovering the true kinematic relative velocity and accurately predicting the quasi-steady lift response. Furthermore, the negligible sensitivity of the quasi-steady lift model lower and higher values of $\varepsilon^*$ highlight the model's robustness in coupling the actuator line formulation with classical unsteady aerodynamic theory, opening up key applications for corrections, which enhance the accuracy of the approach under unsteady regimes, and described in the following subsections.

\subsection{Lift reconstruction from Wagner's function}

\begin{figure}
    \centering
    \includegraphics[width=0.9\linewidth]{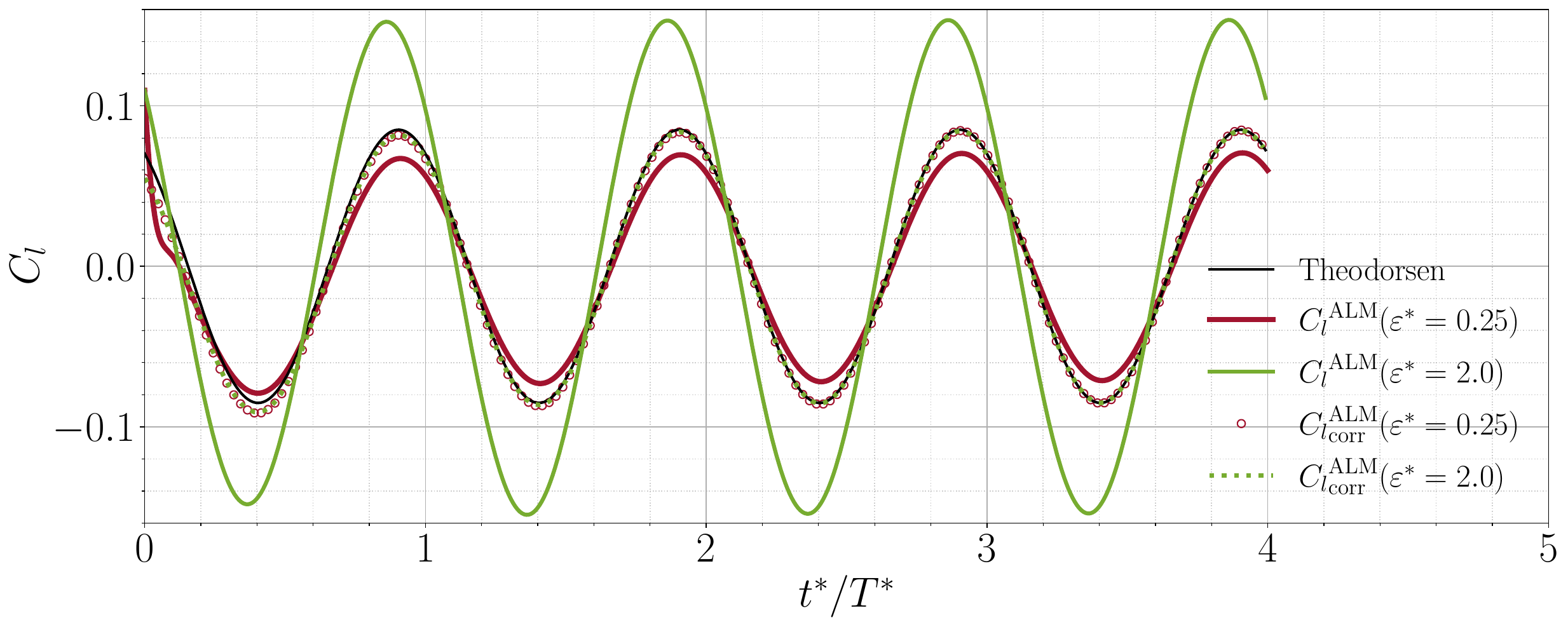}
    \caption{Figure shows the unsteady lift coefficient response as a function of non-dimensional time ($t^* = t/(2\pi b/ U_{\infty}k)$). The classical ALM response is plotted with a red and green solid lines (for $\varepsilon^* = 0.25$ and 2, respectively), the proposed correction is plotted with red and green markesrs (for $\varepsilon^* = 0.25$ and 2, respectively), and the Theodorsen's theory is respresented by the black solid line.}
    \label{fig:ALM_corr}
\end{figure}

Numerical simulations are performed for a range of the regularization parameter $\varepsilon^*$ and several reduced frequencies $k$ between $0.1$ and $1.0$. Both the uncorrected ALM and the proposed corrected ALM were simulated to allow for a direct comparison against the classical approach. Figure \ref{fig:ALM_corr} shows a representative example of the lift coefficient response for a pitching motion case, specifically at $\varepsilon^* = 0.25$ and $2.0$, and a reduced frequency $k = 1.0$, selected because it clearly illustrates a significant reduction in error achieved by the correction. In this figure, the classical ALM (without correction) is represented by red and green solid lines ($\varepsilon^* = 0.25$ and $2.0$, respectively), the corrected ALM by red and green markers ($\varepsilon^* = 0.25$ and $2.0$, respectively), and Theodorsen's theory by the black solid line. As the figure displays, the correction significantly improves the unsteady lift response to a value highly consistent with Theodorsen's theory. Although the correction model is applied with good accuracy since the beginning of the simulation, as shown in Figure \ref{fig:Cl_QS_val}, it must be noted that the corrected ALM exhibits an initial transient behavior where the analytical predictions of Theodorsen's theory are not valid.

    \begin{figure}
       \centering
       \setkeys{Gin}{width=\linewidth}
       \begin{subfigure}[t]{0.7\textwidth}
       \centering
            \includegraphics[width=1\textwidth]{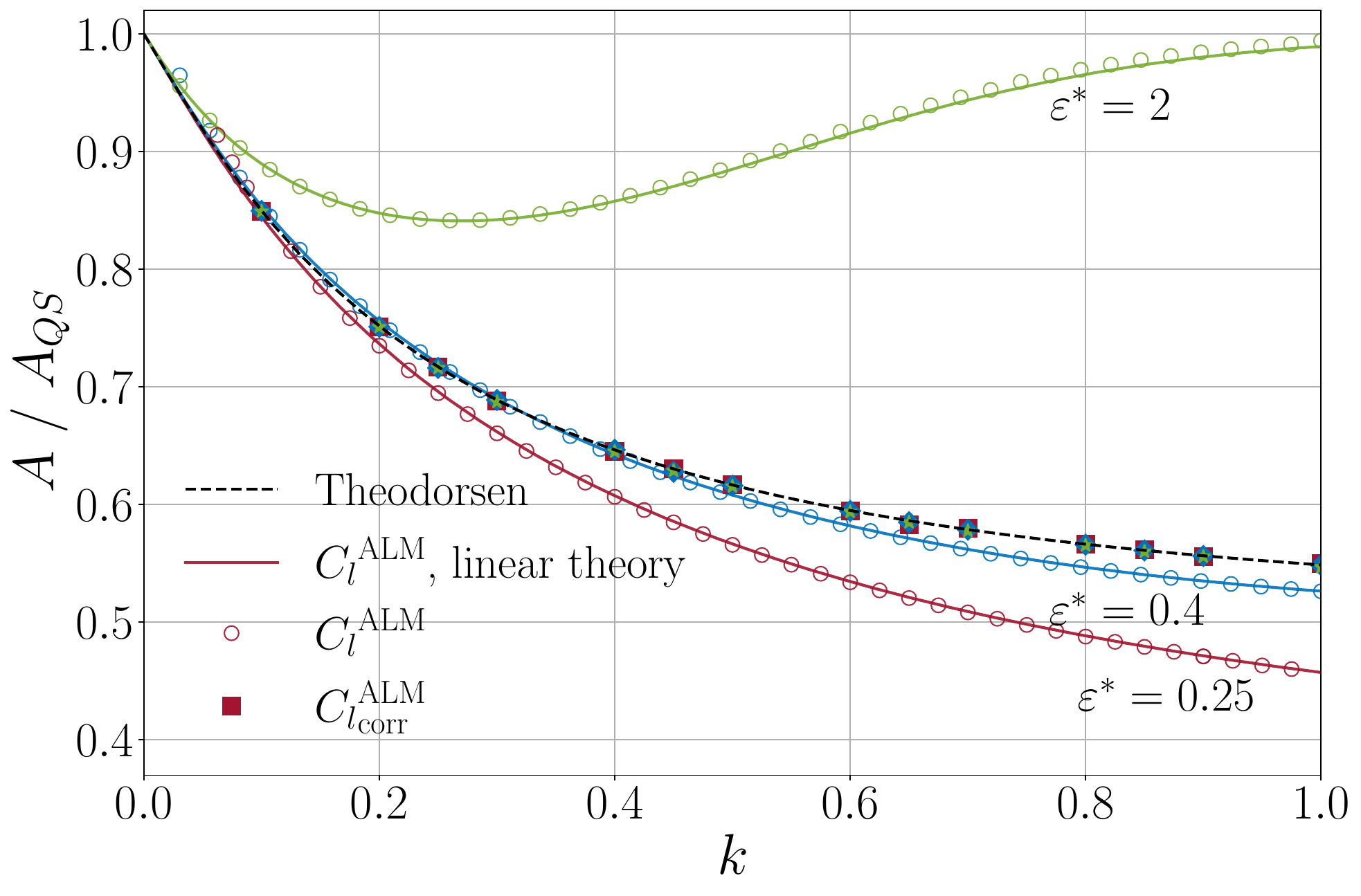}
            \caption{}
            \label{fig:correc_wagner_amp}
       \end{subfigure}
        \hfill
       \begin{subfigure}[t]{0.7\textwidth}
       \centering
            \includegraphics[width=0.90\textwidth]{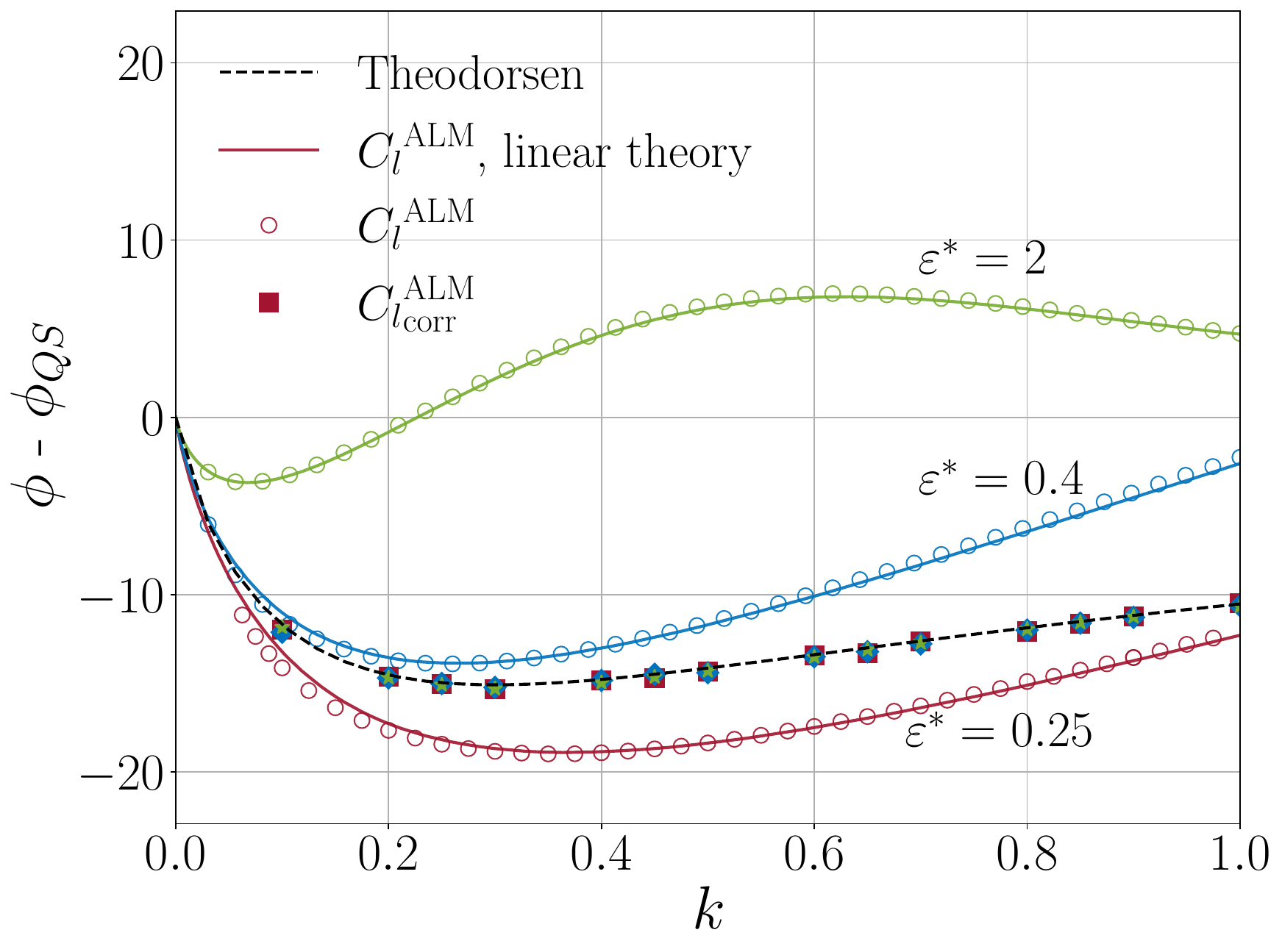}
            \caption{}
            \label{fig:correc_wagner_pha}
       \end{subfigure}

       \caption{Simulation results for ALM at different values of the regularization ratio $\varepsilon^*$ and reduced frequency $k$. The corrected ALM ${C_l}^{ALM}_{cor}$ are plotted with solid square (\textcolor{myred}{$\blacksquare$}), diamond (\textcolor{myblue}{$\blacklozenge$}) and star markers (\textcolor{mygreen}{$\bigstar$}), while uncorrected ALM ${C_l}^{ALM}$ data from \cite{alva2026applicability} are represented by hollow circle markers ($\circ$), both using the same color convention for the ratios $\varepsilon^* = 0.25$, $0.4$, and $2.0$ (red, blue, and green, respectively). Predictions from linear theory \citep{alva2026applicability} are plotted in solid lines, and Theodorsen's theory (considering only the circulatory term) is shown by the black dashed line. Figures (a) and (b) represent the amplitude ratio and phase difference in degrees, respectively. Values of $A_{QS}$ and $\phi_{QS}$ come from equation~\ref{eq:cl_qs_alphag}.}
       \label{fig:freq_wagner}
    \end{figure}

The evaluation of the present correction in the frequency domain is presented in Figure \ref{fig:freq_wagner}. This figure compares the amplitude ratio and phase difference obtained from Theodorsen's theory (black dashed lines), linear theory (solid lines), classical ALM (hollow circle markers), and the corrected ALM (solid markers: \textcolor{myred}{$\blacksquare$}, \textcolor{myblue}{$\blacklozenge$}, \textcolor{mygreen}{$\bigstar$}). For both ALM approaches, the colors red, blue, and green correspond to ratios of $\varepsilon^* = 0.25$, $0.4$, and $2$, respectively. The results include both pitching and plunging motions to demonstrate the model's versatility across different types of unsteady motion. Specifically, the pitching cases evaluate reduced frequencies from $k = 0.1$ to $1$ (in increments of $0.1$), whereas the plunging cases sample selective values ($k = 0.25$, $0.45$, $0.65$, and $0.85$) to maintain visual clarity and prevent marker overcrowding in the plots. Both the amplitude (Figure \ref{fig:correc_wagner_amp}) and phase (Figure \ref{fig:correc_wagner_pha}) results display outstanding agreement between the corrected ALM and Theodorsen's theory. These findings confirm the consistency and reliability of the method, demonstrating that the proposed correction successfully collapses the results over the analytical solution across the complete frequency range for all employed values of the parameter $\varepsilon^*$.

\begin{figure}
    \centering
   \setkeys{Gin}{width=\linewidth}
   \begin{subfigure}[t]{0.49\textwidth}
        \includegraphics[width=1\textwidth]{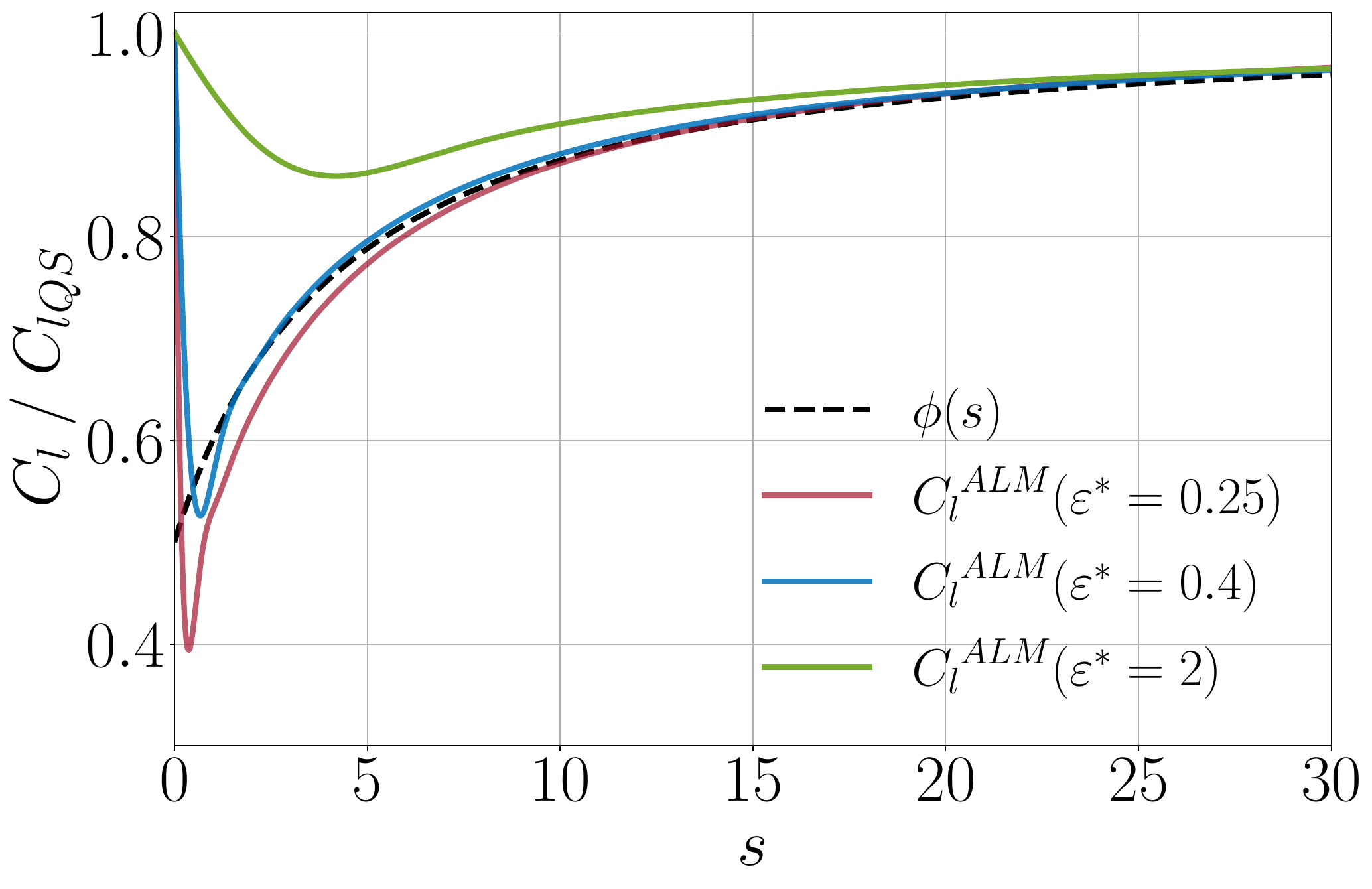}
        \caption{}
        \label{fig:indicial_problem}
   \end{subfigure}
    \hfill
   \begin{subfigure}[t]{0.49\textwidth}
        \includegraphics[width=1\textwidth]{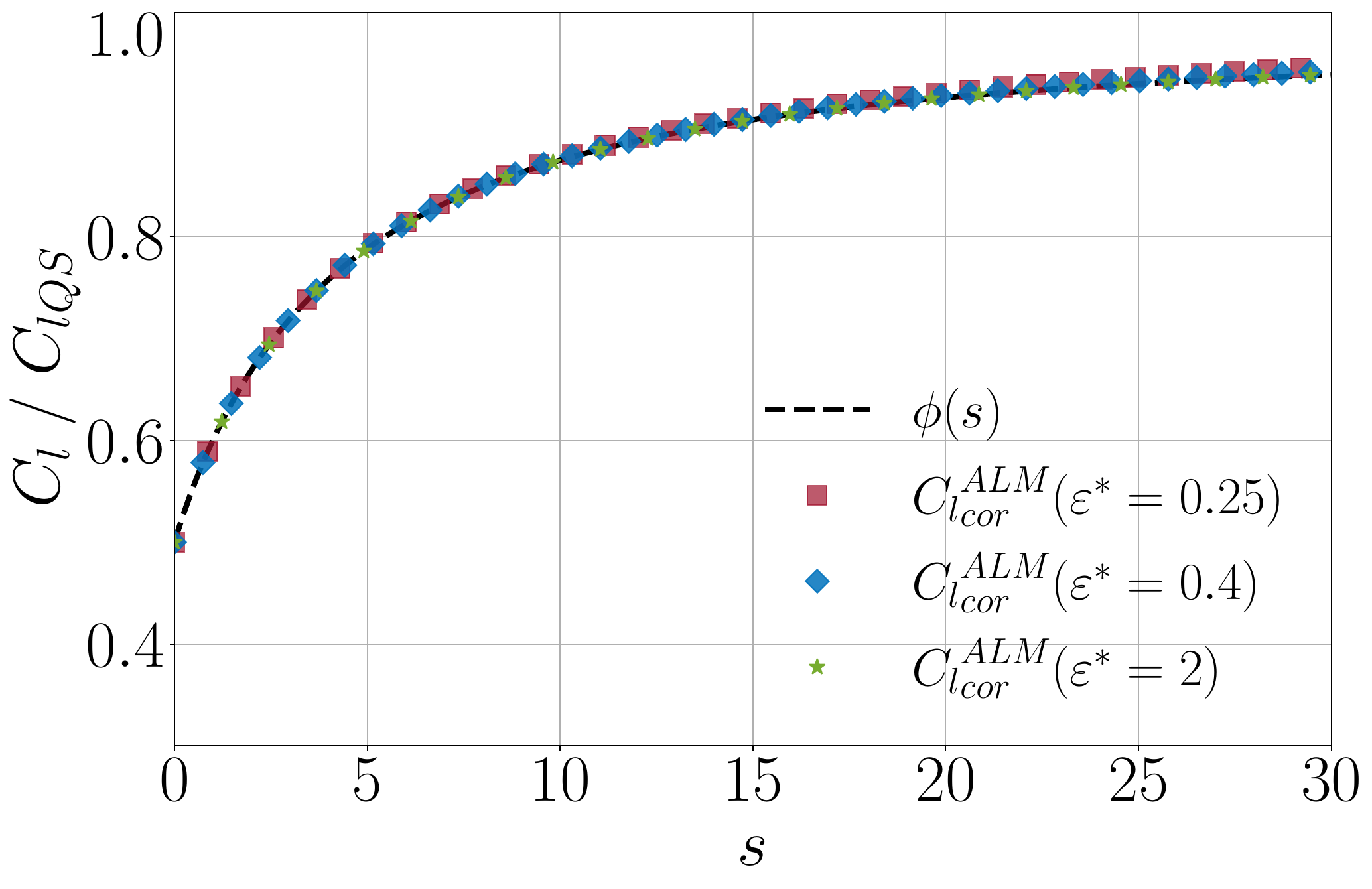}
        \caption{}
        \label{fig:indicial_corrected}
   \end{subfigure}

   \caption{Simulation results for an indicial problem employing ALM across different values of $\varepsilon^*$. Frame \ref{fig:indicial_problem} displays the classical ALM response, whereas frame \ref{fig:indicial_corrected} shows the corrected ALM model response using markers. Wagner's function is represented in both frames by a dashed black line.}
   \label{fig:indicial}
\end{figure}

Furthermore, the robustness of the model is evaluated using a classical indicial problem. For this case, an arbitrary step motion is imposed. Thus, starting from a uniform velocity, a constant angle of attack is applied, defined by:
\begin{equation}
    w^* = \alpha_{0},
\end{equation}
where $\alpha_0 = 1^\circ$ represents a small change in the angle of attack. Considering only the circulatory contribution, the lift coefficient due a change in the angle of attack is given by:
\begin{equation}
    {C_l} = a_0 w^* \phi(s).
\end{equation}

%In addition, the steady-state lift coefficient can be defined as ${C_l}_{SS} =a_0 w^*$, allowing us a direct comparison. %Following a procedure analogous to \S \ref{subsec:quasi-steady_velocity}, \ref{subsec:indicial_induced}, \ref{subsec:2Dcorrection}, the steady-state component of the ALM lift coefficient ${C_l}^{ALM}_{SS}$ is defined as:
% \begin{equation}
%     {C_l}^{ALM}_{SS} = {C_l}^{ALM} - a_0(u^{v*}_y),
% \end{equation}
%this formulation enables the application of the correction model; consequently, ${C_l}^{ALM}_{SS}$ is used instead of ${C_l}^{ALM}_{QS}$ for the indicial problem. 

\noindent To numerically represent this indicial problem, the ALM is employed at a constant angle of attack $\alpha_0$ applied instantaneously from $t = 0$, under a uniform free-stream velocity $U_\infty$. Simulations of various values of $\varepsilon^*$ are compared against the analytical Wagner's function. Frame \ref{fig:indicial_problem} shows that the classical ALM response approaches the analytical curve only when $\varepsilon^* \approx 0.4$, which is consistent with the frequency domain findings. Conversely, frame \ref{fig:indicial_corrected} demonstrates that the correction model yields robust predictions across all tested values of $\varepsilon^*$, thereby validating the correction framework. Since the step function represents the system’s impulse response across an infinite spectrum of frequencies, matching Wagner's function proves that the model accurately captures transient vortex shedding, ensuring its generalizability to arbitrary non-steady motions via Duhamel's superposition integral.

\subsection{Lift reconstruction introducing a target induced velocity}

    \begin{figure}
              \centering
       \setkeys{Gin}{width=\linewidth}
       \begin{subfigure}[t]{0.7\textwidth}
       \centering
            \includegraphics[width=1\textwidth]{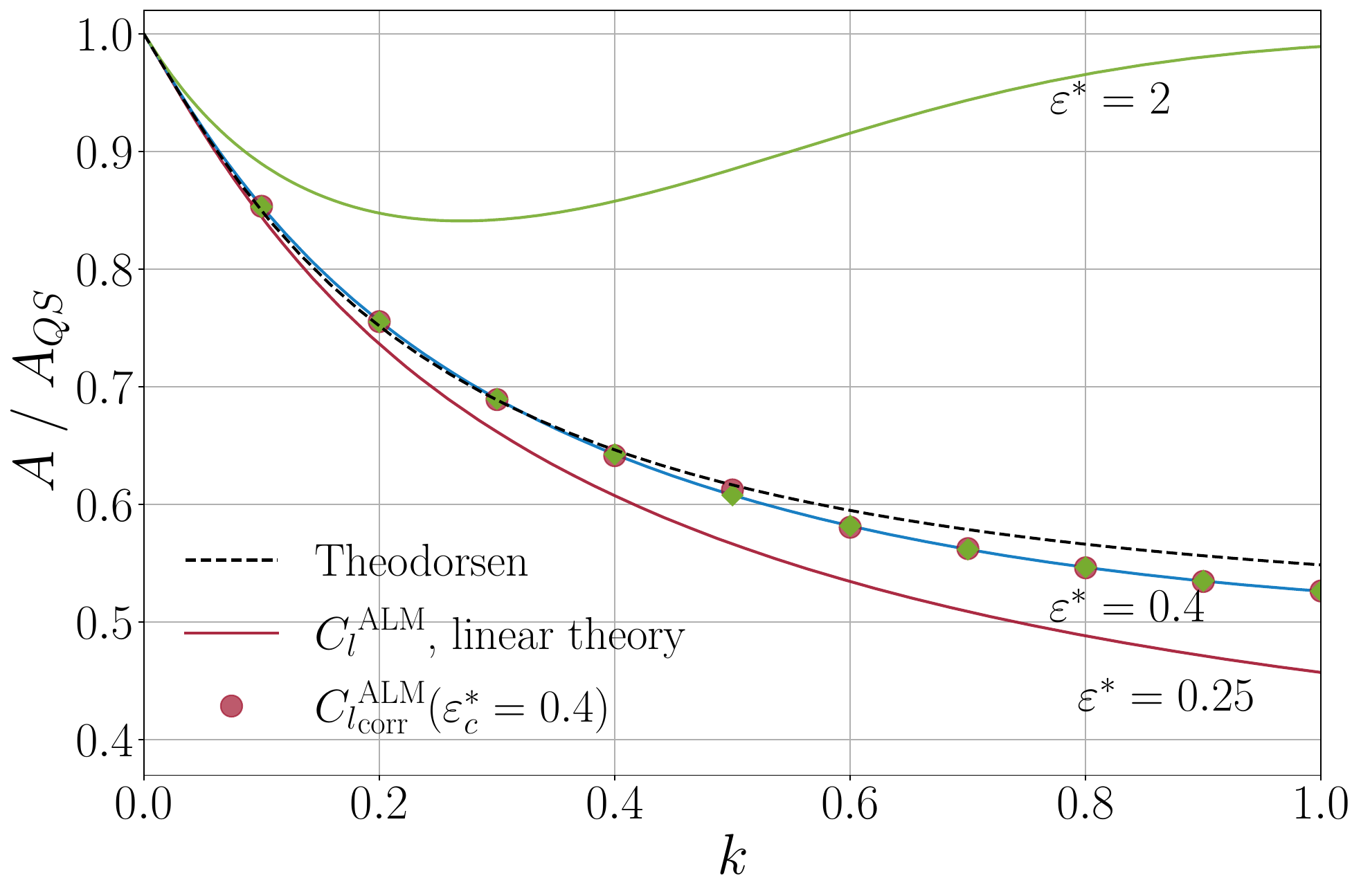}
            \caption{}
       \end{subfigure}
        \hfill
       \begin{subfigure}[t]{0.7\textwidth}
            \centering
            \includegraphics[width=0.90\textwidth]{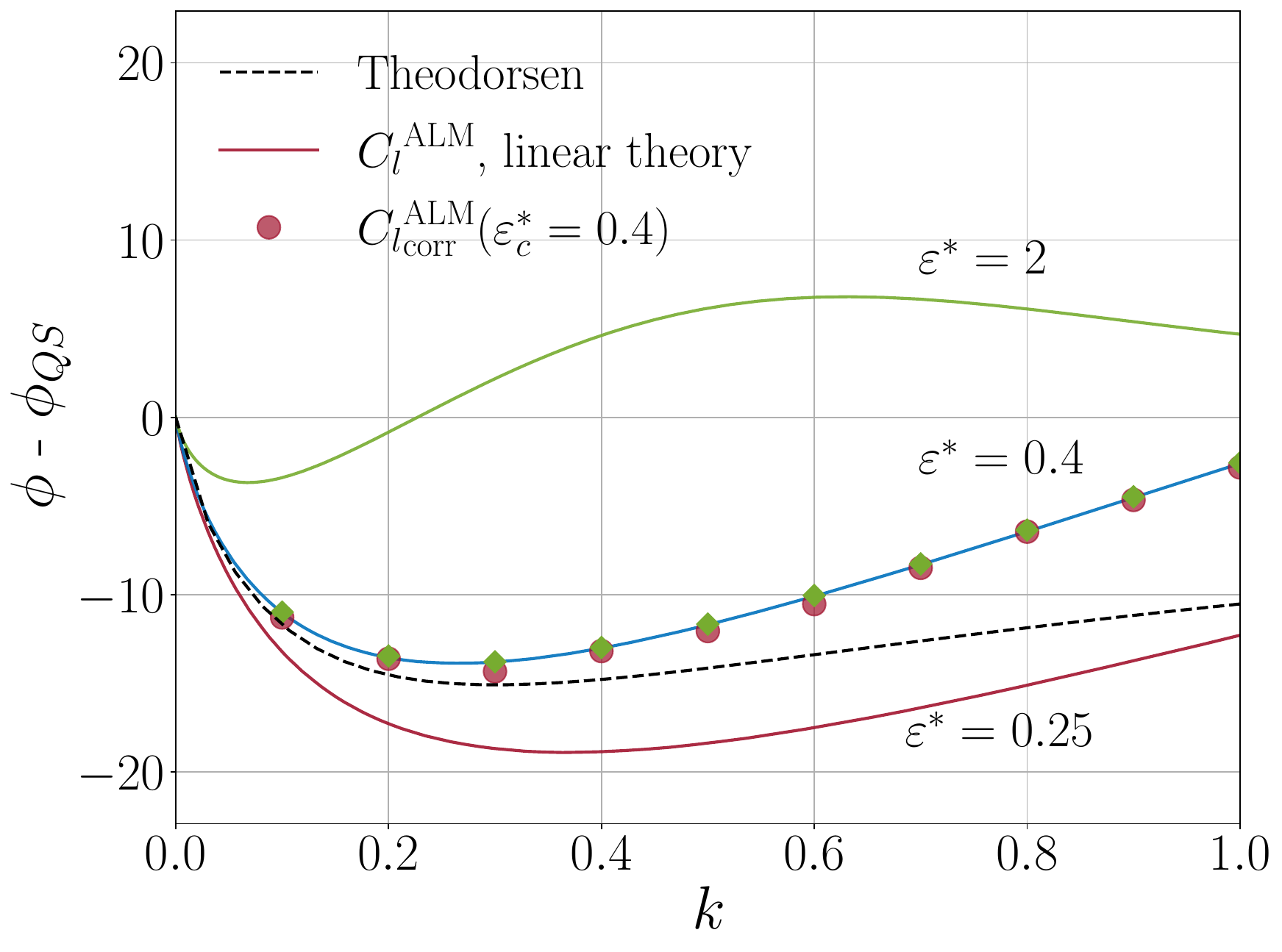}
            \caption{}
       \end{subfigure}
       \caption{Simulation results for ALM incorporating a substituted induced velocity ($\varepsilon^*_c = 0.4$), plotted with red circle markers (\textcolor{myred}{$\bullet$}, for $\varepsilon^* = 0.25$) and green diamond markers (\textcolor{mygreen}{$\blacklozenge$}, for $\varepsilon^* = 2.0$) over the $\varepsilon^* = 0.4$ response. Linear theory is plotted in solid lines. The black dashed line shows the ratio of the lift coefficient between Theodorsen's theory and the quasi-steady case (considering only the circulatory term). Figures (a) and (b) represent the amplitude and phase difference in degrees, respectively. Values of $A_{QS}$ and $\phi_{QS}$ come from (\ref{eq:cl_qs_alphag}).}
       \label{fig:alpha_alphadot_0.4}
    \end{figure}
Another beneficial application of the present method is the substitution of the induced velocity. In (\ref{eq:cl_qs_alm}), the induced velocity related to the Gaussian kernel of the simulation is subtracted. Subsequently, one can add a target induced velocity corresponding to a different value of $\varepsilon^*$, computed directly from the linear model without requiring an additional finer-resolution simulation. Starting from (\ref{eq:cl_qs_alm}) expressed in angle-of-attack form:
\begin{equation}
    {\alpha}_{mQS} = {\alpha}_{ALM} - u^{v*}_{\varepsilon^*},
     \label{eq:v_qs_alm}
\end{equation}
where $u^{v*}_{\varepsilon^*}$ is the non-dimensional induced velocity associated with the Gaussian kernel of the ALM simulation. Then, introducing a target induced velocity $u^{v*}_{\varepsilon^*_c}$:
\begin{equation}
    {\alpha}_{mQS} = {\alpha}_{ALM} - u^{v*}_{\varepsilon^*} + u^{v*}_{\varepsilon^*_c},
     \label{eq:v_qs_alm_mod}
\end{equation}
where $u^{v*}_{\varepsilon^*_c}$ is calculated via (\ref{eq:discretized_induced_velocity}) and the target induced velocity is defined by:
\begin{equation}
    u_{\varepsilon^*_c}^{v*}(n\Delta t) = \frac{c^*_{\varepsilon_c}}{2}\sum_{i=0}^{n-1} \left[ \varphi((n-i)\Delta t^*_{\varepsilon_c}) -\varphi((n-i-1)\Delta t^*_{\varepsilon_c}) \right] C_l (i\Delta t).
    \label{eq:discretized_induced_velocity}
\end{equation}
where $\varepsilon_c$ is the target smearing function, $c^*_{\varepsilon_c}$ is the chord non-dimensionalized by $\varepsilon_c$ (i.e., $c/\varepsilon_c$), and $t^*_{\varepsilon_c}$ is the time non-dimensionalized by $U_{\infty}/\varepsilon_c$. In practice, selecting $\varepsilon^*_c$ within the optimal range identified in previous studies ($\varepsilon^* \approx 0.33\text{--}0.4$, see \citet{taschner2025unsteady, alva2026applicability}) enables a coarse-grid simulation with a large $\varepsilon^*$ to reproduce the unsteady aerodynamic response of a much finer $\varepsilon^*_c$ simulation without increasing the mesh cost.

\noindent Figure \ref{fig:alpha_alphadot_0.4} shows the results when substituting the induced velocity to match a target ratio $\varepsilon^*_c=0.4$ and ${\varepsilon^*}$= 0.25, 2 (plotted with red circle and green diamond markers, respectively). These results involve both pitching motions (evaluated at reduced frequencies of $k = 0.1, 0.3, 0.5, 0.7$, and $0.9$) and plunging motions (evaluated at $k = 0.2, 0.4, 0.6, 0.8$, and $1.0$). The corrected ALM results demonstrate strong agreement with the simulation with $\varepsilon^*=0.4$, which has a good agreement with Theodorsen's theory, particularly across the evaluated reduced frequencies, successfully aligning the uncorrected simulations with the analytical baseline.

A natural question arises regarding the reason for using this method, substituting an induced velocity with one corresponding to a different $\varepsilon^*$, instead of employing Wagner's function directly, as was done in the previous subsection. The reason lies in the dimensionality and nature of the simulation. As previously discussed, Wagner's function is an analytical model developed under strict conditions, such as a 2D framework and fully developed quasi-steady state, which are not considered in complex 3D simulations. 
Therefore, replacing the original smearing parameter with a well-chosen target value allows the proposed model to be flexibly applied to various types of three-dimensional simulation environments. This concept was demonstrated in preliminary 3D ALM simulations by \cite{silva2026investigation}, who employed a free-wake vortex-based smearing correction to account for unsteady effects, analogous to that used for steady three-dimensional effects \citep{kleine2023non}.

Moreover, it is expected that, by including other unsteady models, for example dynamic stall models, more complex unsteady behaviours can be reproduced in ALM simulations from quasi-steady velocities, removing the influence of the smearing parameter in unsteady effects.
\section{Conclusions and discussions}

In the present study, a model for the quasi-steady velocity based on the linear theory within the ALM framework was successfully developed and validated. This framework enables unsteady aerodynamic corrections by first isolating and subtracting the artificial induced velocity caused by the Gaussian smearing parameter. The resulting quasi-steady lift is then used alongside Duhamel's integral and Wagner's function to accurately reconstruct the true unsteady ALM lift response.

Two-dimensional numerical simulations were performed across various smearing ratios ($\varepsilon_c = 0.25, 0.4$, and $2$) and reduced frequencies ($k \in [0.1, 1]$) for both pitching and plunging motions. The results demonstrate excellent agreement between the corrected ALM and Theodorsen's theory. Crucially, the proposed formulation maintains high accuracy even for large smearing parameters and high reduced frequencies, a major limitation in previous studies \citep{taschner2025unsteady,alva2026applicability}. This correction method is further confirmed by the indicial problem, which is not restricted to a specific reduced frequency but rather spans an infinite frequency spectrum while yielding consistently accurate results for the corrected model.

Furthermore, the model allows for lift reconstruction via target velocity substitution, where the kernel-induced velocity is replaced by one corresponding to a different smearing parameter. This capability is particularly advantageous in complex scenarios where analytical indicial functions are unavailable, such as three-dimensional simulations or dynamic stall regimes, providing a flexible path to improve numerical predictions without relying on 2D analytical theory.

As noted by \cite{alva2026applicability}, a fundamental limitation of the classical ALM is its dependency on steady-state aerodynamic lookup tables to compute the lift coefficient, despite the inherently unsteady nature of the flow. The present work directly addresses this inconsistency. By evaluating the induced velocity through the ALM indicial function, the proposed formulation enables the computation of an unsteady lift coefficient that accurately takes into account the history of the flow within the ALM. This finding is particularly valuable for aerodynamic applications that depend heavily on accurate instantaneous aerodynamic loads, such as aeroelasticity.

From a numerical point of view, an adequate temporal resolution (time steps per period) is required to ensure the convergence of Duhamel’s integral, particularly for the extended period scales characteristic of low reduced frequencies. Overall, this methodology substantially enhances the practical utility of the ALM. By allowing the use of larger smearing parameters ($\varepsilon/c$) without sacrificing the accuracy of unsteady load predictions, the computational cost can be significantly reduced through simple implementation. Consequently, these findings provide a robust framework for extending the ALM for complex unsteady regimes, including dynamic stall, compressible subsonic flows, and aeroelastic applications.

%%%%%%%%%%%%%

\section*{Acknowledgement}
E.A. acknowledges the financial support received from Funda\c c\~ao de Amparo à Pesquisa do Estado de S\~ao Paulo (FAPESP) under Grant No. 2023/12528-1, 2024/22374-4 and grant 2021/11258-5 - Flight and Mobility Innovation Center (FLYMOV). V.G.K. acknowledges funding by Finep and Embraer S.A. under the research project Advanced Studies in Flight Physics and Control, contract number 01.22.0552.00.

\bibliographystyle{jfm}
\bibliography{jfm}

@article{alva2026applicability,
  title={On the applicability of the actuator line method for unsteady aerodynamics},
  author={Alva, El{\'\i}as and Kleine, Vitor G and Cavalieri, Andr{\'e} VG},
  journal={Journal of Fluid Mechanics},
  volume={1028},
  pages={A7},
  year={2026},
  publisher={Cambridge University Press}
}

@inproceedings{andersen2016statistics,
  title={Statistics of LES simulations of large wind farms},
  author={Andersen, S{\o}ren Juhl and S{\o}rensen, Jens N{\o}rk{\ae}r and Mikkelsen, Robert and Ivanell, Stefan},
  booktitle={Journal of Physics: Conference Series},
  volume={753},
  number={3},
  pages={032002},
  year={2016},
  organization={IOP Publishing}
}

@article{arabgolarcheh2022modeling,
  title={Modeling of near wake characteristics in floating offshore wind turbines using an actuator line method},
  author={Arabgolarcheh, Alireza and Jannesarahmadi, Sahar and Benini, Ernesto},
  journal={Renewable Energy},
  volume={185},
  pages={871--887},
  year={2022},
  publisher={Elsevier}
}

@book{bisplinghoff2013aeroelasticity,
  title={Aeroelasticity},
  author={Bisplinghoff, Raymond L and Ashley, Holt and Halfman, Robert L},
  year={2013},
  publisher={Courier Corporation}
}

@article{burns2020dedalus,
  title={Dedalus: A flexible framework for numerical simulations with spectral methods},
  author={Burns, Keaton J and Vasil, Geoffrey M and Oishi, Jeffrey S and Lecoanet, Daniel and Brown, Benjamin P},
  journal={Physical Review Research},
  volume={2},
  number={2},
  pages={023068},
  year={2020},
  publisher={APS}
}

@article{chuang2025investigation,
  title={Investigation of Structural Nonlinearity Effects on the Aeroelastic and Wake Characteristics of a 15 MW Wind Turbine},
  author={Chuang, Zhenju and Xia, Lulin and Qu, Yan and Li, Wenhua and Li, Jiawen},
  journal={Journal of Marine Science and Engineering},
  volume={13},
  number={1},
  pages={116},
  year={2025},
  publisher={MDPI}
}

@article{daug2020new,
  title={A new tip correction for actuator line computations},
  author={Da{\u{g}}, Kaya Onur and S{\o}rensen, Jens N{\o}rk{\ae}r},
  journal={Wind Energy},
  volume={23},
  number={2},
  pages={148--160},
  year={2020},
  publisher={Wiley Online Library}
}

@phdthesis{kleine2022onstability,
  title={On stability of vortices and vorticity generated by actuator lines},
  author={Kleine, Vitor G},
  year={2022},
  school={KTH Royal Institute of Technology}
}

@article{kleine2022stability,
  title={The stability of wakes of floating wind turbines},
  author={Kleine, Vitor G and Franceschini, Lucas and Carmo, Bruno S and Hanifi, Ardeshir and Henningson, Dan S},
  journal={Physics of Fluids},
  volume={34},
  number={7},
  year={2022},
  publisher={AIP Publishing}
}

@article{kleine2023non,
  title={Non-iterative vortex-based smearing correction for the actuator line method},
  author={Kleine, Vitor G and Hanifi, Ardeshir and Henningson, Dan S},
  journal={Journal of Fluid Mechanics},
  volume={961},
  pages={A29},
  year={2023},
  publisher={Cambridge University Press}
}

@article{kleine2023simulating,
  title={Simulating airplane aerodynamics with body forces: actuator line method for nonplanar wings},
  author={Kleine, Vitor G and Hanifi, Ardeshir and Henningson, Dan S},
  journal={AIAA Journal},
  volume={61},
  number={5},
  pages={2048--2059},
  year={2023},
  publisher={American Institute of Aeronautics and Astronautics}
}

@article{martinez2019filtered,
  title={Filtered lifting line theory and application to the actuator line model},
  author={Mart{\'\i}nez-Tossas, Luis A and Meneveau, Charles},
  journal={Journal of Fluid Mechanics},
  volume={863},
  pages={269--292},
  year={2019},
  publisher={Cambridge University Press}
}

@article{meyer2019vortex,
  title={A vortex-based tip/smearing correction for the actuator line},
  author={Meyer Forsting, Alexander Raul and Pirrung, Georg Raimund and Ramos-Garc{\'\i}a, N{\'e}stor},
  journal={Wind Energy Science Discussions},
  volume={2019},
  pages={1--22},
  year={2019},
  publisher={G{\"o}ttingen, Germany}
}

@article{Kleine2026study,
doi = {10.1088/1742-6596/3224/4/042066},
url = {https://doi.org/10.1088/1742-6596/3224/4/042066},
year = {2026},
month = {may},
publisher = {IOP Publishing},
volume = {3224},
number = {4},
pages = {042066},
author = {Kleine, Vitor G. and Herrera, Matias},
title = {Study of flutter instability using the actuator line method for wind energy harvesting devices},
journal = {Journal of Physics: Conference Series},
}

@inproceedings{quesada2026numerical,
  author    = {Quesada, {\'A}lvaro AG and Cavalieri, Andr{\'e} VG and Kleine, Vitor G and Silvestre, Fl{\'a}vio J},
  title     = {Numerical Validation of Actuator Line Method for Subcritical Flutter prediction},
  booktitle = {International Forum on Aeroelasticity and Structural Dynamics - IFASD 2026, IFASD-2026-186},
  year      = {2026},
  address   = {Goettingen, Germany},
  month     = {jun}
}

@inproceedings{Sa2026computationally,
  author    = {de S{\'a}, Jo{\~a}o Gabriel de Souza Ribeiro and Kleine, Vitor G and Ribeiro, Fl{\'a}vio Luiz Cardoso and Korb, Henry and Mohammadi, Mohammad Mehdi and Ivanell, Stefan},
  title     = {A computationally efficient Aeroelastic Model of Wind Turbine Blades Integrated with a Lattice Boltzmann Method Solver},
  booktitle = {International Forum on Aeroelasticity and Structural Dynamics - IFASD 2026, IFASD-2026-219},
  year      = {2026},
  publisher = {IFASD},
  address   = {Goettingen, Germany},
  month     = {jun}
}

@inproceedings{silva2026investigation,
  author    = {Silva, Filipe EC and Kleine, Vitor G and Neto, Ant{\^o}nio B Guimar{\~a}es},
  title     = {Investigation of a Vortex-Based Three-Dimensional Correction for Unsteady Effects in the Actuator Line Method},
  booktitle = {International Forum on Aeroelasticity and Structural Dynamics - IFASD 2026, IFASD-2026-273},
  year      = {2026},
  publisher = {IFASD},
  address   = {Goettingen, Germany},
  month     = {jun}
}

@article{shives2013mesh,
  title={Mesh and load distribution requirements for actuator line CFD simulations},
  author={Shives, Michael and Crawford, Curran},
  journal={Wind Energy},
  volume={16},
  number={8},
  pages={1183--1196},
  year={2013},
  publisher={Wiley Online Library}
}

@article{sorensen2002numerical,
  title={Numerical modeling of wind turbine wakes},
  author={S{\o}rensen, Jens Nork{\ae}r and Shen, Wen Zhong},
  journal={J. Fluids Eng.},
  volume={124},
  number={2},
  pages={393--399},
  year={2002}
}

@article{sorensen2015simulation,
  title={Simulation of wind turbine wakes using the actuator line technique},
  author={S{\o}rensen, Jens N and Mikkelsen, Robert F and Henningson, Dan S and Ivanell, Stefan and Sarmast, Sasan and Andersen, S{\o}ren J},
  journal={Philosophical Transactions of the Royal Society A: Mathematical, Physical and Engineering Sciences},
  volume={373},
  number={2035},
  pages={20140071},
  year={2015},
  publisher={The Royal Society Publishing}
}

@article{taschner2025unsteady,
  title={Unsteady aerodynamic loads on pitching aerofoils represented by Gaussian body force distributions},
  author={Taschner, Emanuel and Deskos, Georgios and Kuhn, Michael B and van Wingerden, Jan-Willem and Mart{\'\i}nez-Tossas, Luis A},
  journal={Journal of Fluid Mechanics},
  volume={1024},
  pages={A15},
  year={2025},
  publisher={Cambridge University Press}
}

@techreport{theodorsen1935general,
  title={General theory of aerodynamic instability and the mechanism of flutter},
  author={Theodorsen, Theodore},
  year={1935}
}

@article{trigaux2024investigation,
  title={Investigation of blade flexibility effects on the loads and wake of a 15 MW wind turbine using a flexible actuator line method},
  author={Trigaux, Francois and Chatelain, Philippe and Winckelmans, Gr{\'e}goire},
  journal={Wind Energy Science},
  volume={9},
  number={8},
  pages={1765--1789},
  year={2024},
  publisher={Copernicus GmbH}
}

@article{troldborg2014simple,
  title={A simple atmospheric boundary layer model applied to large eddy simulations of wind turbine wakes},
  author={Troldborg, Niels and S{\o}rensen, Jens N and Mikkelsen, Robert and S{\o}rensen, Niels N},
  journal={Wind Energy},
  volume={17},
  number={4},
  pages={657--669},
  year={2014},
  publisher={Wiley Online Library}
}

@article{wagner1925entstehung,
  title={{\"U}ber die Entstehung des dynamischen Auftriebes von Tragfl{\"u}geln},
  author={Wagner, Herbert},
  journal={ZAMM-Journal of Applied Mathematics and Mechanics/Zeitschrift f{\"u}r Angewandte Mathematik und Mechanik},
  volume={5},
  number={1},
  pages={17--35},
  year={1925},
  publisher={Wiley Online Library}
}

@article{wang2024wake,
  title={Wake characteristics and vortex structure evolution of floating offshore wind turbine under surge motion},
  author={Wang, Tengyuan and Cai, Chang and Liu, Junbo and Peng, Chaoyi and Wang, Yibo and Sun, Xiangyu and Zhong, Xiaohui and Zhang, Jingjing and Li, Qingan},
  journal={Energy},
  volume={302},
  pages={131788},
  year={2024},
  publisher={Elsevier}
}

@article{wickersheim2024noise,
  title={Noise prediction of a distributed propulsion system using the actuator line method},
  author={Wickersheim, Robin and Ke{\ss}ler, Manuel and Kr{\"a}mer, Ewald},
  journal={AIAA Journal},
  volume={62},
  number={3},
  pages={1123--1135},
  year={2024},
  publisher={American Institute of Aeronautics and Astronautics}
}

@article{xu2024numerical,
  title={Numerical analysis of aero-hydrodynamic wake flows of a floating offshore wind turbine subjected to atmospheric turbulence inflows},
  author={Xu, Shun and Yang, Xiaolong and Zhao, Weiwen and Wan, Decheng},
  journal={Ocean Engineering},
  volume={300},
  pages={117498},
  year={2024},
  publisher={Elsevier}
}

\end{document}